\documentclass[aps,prd,nofootinbib,twocolumn,preprintnumbers,floatfix,superscriptaddress,bibliography]{revtex4-2}
\usepackage[colorlinks, linkcolor=red, anchorcolor=blue, citecolor=blue, colorlinks=true, urlcolor=blue]{hyperref}
\usepackage{amssymb}
\usepackage{amsmath}
\usepackage{amsthm}
\usepackage{lipsum}
\usepackage{graphicx}
\usepackage{indentfirst}
\usepackage{subfigure}
\usepackage{ulem}
\usepackage{bm}
\usepackage{mathrsfs}
\usepackage{pifont}
\usepackage{threeparttable}
\usepackage{bbding}
\usepackage{gensymb}
\usepackage{breakurl}
\usepackage{epstopdf}
\usepackage[figuresright]{rotating}
\usepackage{fontawesome}

\begin{document}

\title{ALP-photon coupling constraints from three-year LHAASO observations of Mrk 421}


\author{Yugen Lin}
\email{linyugen@itp.ac.cn}
\affiliation{Institute of Theoretical Physics, Chinese Academy of Sciences, Beijing 100190, China}

\author{Lin-Qing Gao}
\email[Corresponding author:\,]{gaolq@csust.edu.cn}
\affiliation{School of Physics and Electronic Sciences, Changsha University of Science and Technology, Changsha 410114, China}

\author{Jun-Guang Guo}
\email[Corresponding author:\,]{guoasd1414@foxmail.com}
\affiliation{School of Physics and Electronic Engineering, Jiaying University, Meizhou 514015, China}

\author{Hai-Jun Li}
\email[Corresponding author:\,]{lihaijun@ynu.edu.cn}
\affiliation{Department of Physics, Yunnan University, Kunming 650091, China}

\date{\today}

\begin{abstract}

Axion-like particles (ALPs) may mix with photons in astrophysical magnetic fields, imprinting spectral distortions on the very-high-energy (VHE) gamma-rays of blazars.
The nearby BL Lac object Markarian\,421 (Mrk\,421; $z=0.031$) is a prime target for such a search.
In this work, we constrain the ALP-photon coupling using three years of data, from 2021 to 2024, collected by Fermi-LAT and the Large High Altitude Air Shower Observatory (LHAASO).
After the quiescent period in 2021, Mrk\,421 entered an active phase in 2022, and 23 VHE outbursts were recorded during the campaign.
We analyze the time-averaged broadband spectral energy distributions (SEDs) of the four calendar years 2021, 2022, 2023, and 2024, together with the full three-year period from March 2021 to March 2024, five epochs in total, with ALP-photon oscillations taken into account in the jet and the Galactic magnetic fields.
Each epoch is fitted separately.
Using the ${\rm CL}_s<0.05$ exclusion criterion, we obtain from the three-year epoch a 95\% ${\rm CL}_s$ exclusion limit of $g_{a\gamma}\lesssim3.0\times10^{-12}\,\rm GeV^{-1}$ for the ALP mass range $5.0\times10^{-9}\,\mathrm{eV}\lesssim m_a\lesssim4.0\times10^{-8}\,\mathrm{eV}$.
For this mass range, the limit is stronger than the earlier Mrk\,421 limits obtained with different VHE instruments and exposure windows and is comparable to the strongest astrophysical constraints.

\end{abstract}
\maketitle

\section{Introduction}

Axions and axion-like particles (ALPs), arising as pseudo-Nambu-Goldstone bosons from the spontaneous breaking of global symmetries, are well-motivated candidates for physics beyond the Standard Model (SM).
While the canonical QCD axion~\cite{Peccei:1977hh, Peccei:1977ur, Weinberg:1977ma, Wilczek:1977pj} was originally postulated to resolve the strong CP problem and also serves as a compelling cold dark matter (DM) candidate via the misalignment mechanism~\cite{Preskill:1982cy, Abbott:1982af, Dine:1982ah}, ALPs emerge generically in string compactifications and other extensions of the SM~\cite{Arvanitaki:2009fg, Svrcek:2006yi}.
Unlike the QCD axion, ALPs possess masses and couplings that are largely independent parameters, allowing them to constitute DM or act as mediators of new interactions without necessarily addressing the strong CP problem.

A defining feature of these particles is their coupling to photons, described by the dimension-5 effective operator $\mathcal{L} \supset -\frac{1}{4}g_{a\gamma} a F_{\mu\nu}\tilde{F}^{\mu\nu}$, where $a$ is the ALP field, $g_{a\gamma}$ denotes the coupling strength, and $F_{\mu\nu}$ ($\tilde{F}^{\mu\nu}$) is the electromagnetic field tensor (and its dual).
In the presence of external magnetic fields, this interaction induces ALP-photon oscillations analogous to neutrino flavor mixing.
For very-high-energy (VHE) photons traversing astrophysical magnetic environments, such conversions can produce distinct observational signatures, most notably an effective reduction of gamma-ray attenuation at TeV energies~\cite{Mirizzi:2007hr, Hooper:2007bq, Simet:2007sa, Fairbairn:2009zi}.
Since the conversion \mbox{probability} is \mbox{energy dependent}, ALP-photon mixing modifies the spectral shape rather than only its normalization.

Specifically, VHE gamma-rays emitted by extragalactic sources such as active galactic nuclei (AGN) are conventionally expected to be attenuated by the extragalactic background light (EBL) through electron-positron pair production ($\gamma_{\rm TeV} + \gamma_{\rm EBL} \to e^+ + e^-$).
However, if a fraction of these photons convert into ALPs within the source magnetic field, they can propagate unimpeded through the EBL-dominated intergalactic medium before reconverting into detectable photons in the Milky Way's magnetic field.
This mechanism can potentially reduce the effective attenuation relative to that predicted by pure EBL models~\cite{HESS:2007xak, MAGIC:2008sib}.
Consequently, precise measurements of VHE spectra provide a powerful probe for constraining the ALP parameter space~\cite{Kohri:2017ljt, Zhang:2018wpc, Libanov:2019fzq, Long:2019nrz, Guo:2020kiq, Cheng:2020bhr, Li:2022jgi, Pant:2022ibi, Jacobsen:2022swa, Mastrototaro:2022kpt, LHAASO:2023lkv, Pant:2023lnz, Gao:2023und, Li:2023qyr, Guo:2024oqo, Porras-Bedmar:2024uql, Gao:2024wpn, Zhou:2025txk, Li:2025ipq, Tian:2025lkp, VERITAS:2025ett, Kohri:2025sts, DeMarchi:2026pak, Guo:2026cre, HAWC:2026qwd}; see Ref.~\cite{Galanti:2022ijh} for a comprehensive review.

In this work, we use VHE gamma-ray observations of the nearby high-frequency peaked BL Lac (HBL) blazar Markarian\,421 (Mrk\,421; $z=0.031$) to constrain the ALP-photon coupling.
Located at $\rm R.A.=11^h04^m27.31^s$, $\rm Dec.=+38^\circ12'31.8''$ (J2000) and also cataloged as TeV\,J1104+382, 1ES\,1101+384, and PG\,1101+385~\cite{1991rc3..book.....D}, Mrk\,421 exhibits weak or absent broad emission lines in its optical spectrum~\cite{Urry:1995mg, Abdo:2009iq}.
Its proximity and bright, variable VHE emission make it a sensitive probe for ALP-photon oscillations: the relatively low redshift minimizes uncertainties from EBL absorption modeling, while the source magnetic field can be inferred from multiwavelength modeling, enabling ALP-photon conversion within the source region to be modeled~\cite{Li:2020pcn, Li:2021gxs, Li:2024zst, Gao:2023dvn}.
Notably, Mrk\,421 was the first AGN detected at VHE gamma-rays by the Whipple 10-m Observatory in 1992~\cite{Punch:1992xw}, establishing it as a benchmark source for TeV astrophysics and new physics searches.
Recently, long-term gamma-ray spectra of Mrk\,421 have been obtained from observations by the Large High Altitude Air Shower Observatory (LHAASO) with a three-year exposure from March 2021 to March 2024~\cite{LHAASO:2026ujz}.
The campaign covers both the quiescent state in 2021 and the active period beginning in 2022.
The unprecedented sensitivity of LHAASO in the $0.4$-$20\,\rm TeV$ range, combined with the precise GeV-band coverage of the Large Area Telescope on board NASA's Fermi Gamma-ray Space Telescope (Fermi-LAT), enables a broadband spectral energy distribution (SED) analysis that is critical for distinguishing ALP-induced spectral distortions from intrinsic astrophysical variability and EBL attenuation effects.
Specifically, we analyze the time-averaged broadband SEDs of the four calendar years 2021, 2022, 2023, and 2024, together with the SED of the full three-year period 2021-2024, i.e., five epochs in total.
By modeling each SED while self-consistently incorporating ALP-photon conversion in the source and Galactic magnetic fields, we derive updated constraints on the ALP parameter space.
From the three-year epoch, using the ${\rm CL}_s<0.05$ exclusion criterion, we obtain the upper limit $g_{a\gamma} \lesssim 3.0\times 10^{-12} \, {\rm GeV}^{-1}$ for the ALP mass range $5.0\times10^{-9}\,\mathrm{eV}\lesssim m_a\lesssim4.0\times10^{-8}\,\mathrm{eV}$.
This limit is stronger than earlier Mrk\,421 bounds obtained with different VHE instruments and exposure windows.

The rest of this paper is organized as follows.
Sec.~\ref{sec_null} presents the SED fitting of Mrk\,421 under the null hypothesis for the five epochs, establishing the baseline intrinsic emission and EBL absorption without ALP-photon conversions.
Sec.~\ref{sec_ALP} details the ALP hypothesis, including ALP-photon oscillations in the jet and the Galactic magnetic field as well as EBL absorption in the intergalactic medium.
Constraints on the ALP parameter space for the five epochs are derived and compared with previous astrophysical bounds in Sec.~\ref{sec_results}.
Finally, Sec.~\ref{sec_conclusion} summarizes and discusses our results.

\section{Gamma-ray observations and null hypothesis}
\label{sec_null}

\begin{figure*}[t]
\centering
\includegraphics[width=0.33\textwidth]{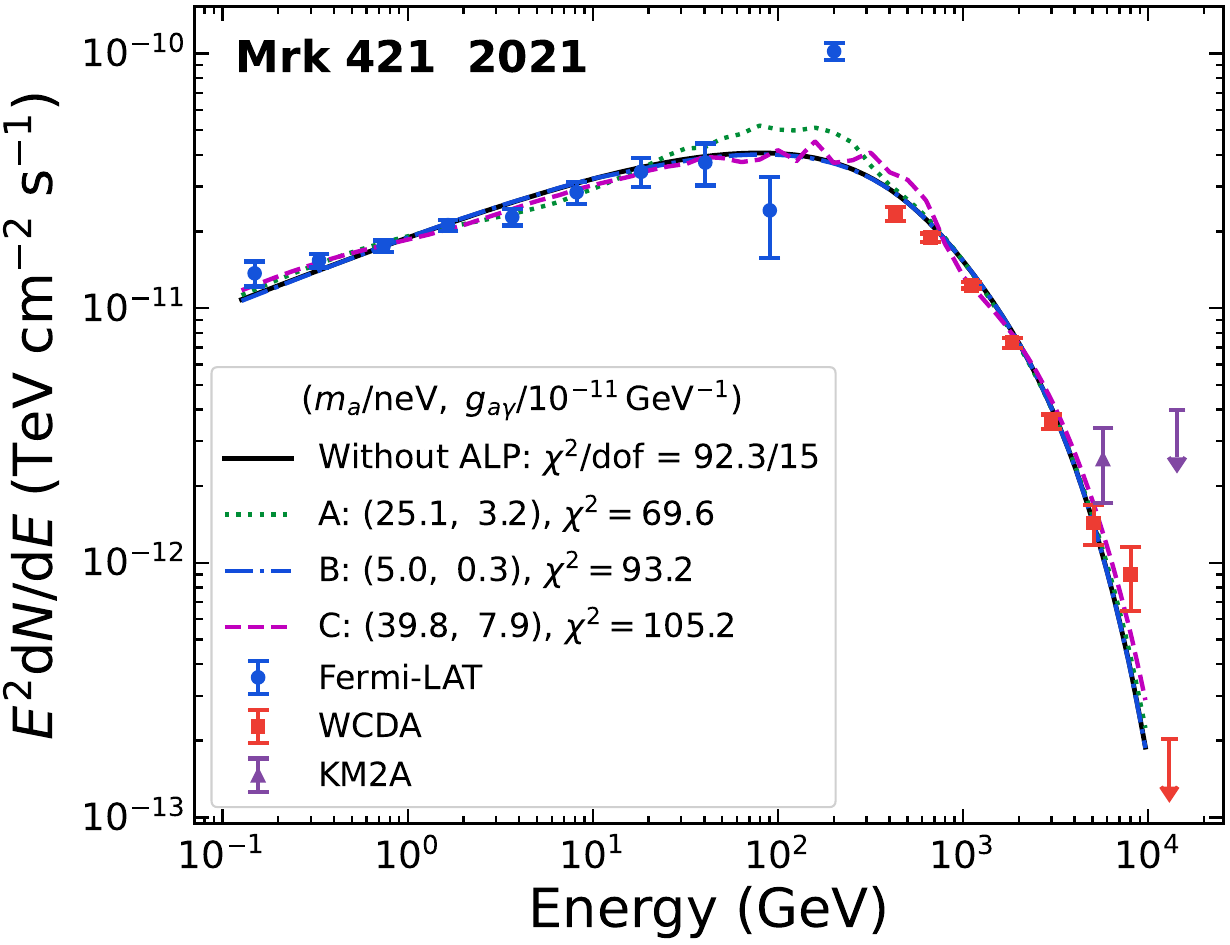}\includegraphics[width=0.33\textwidth]{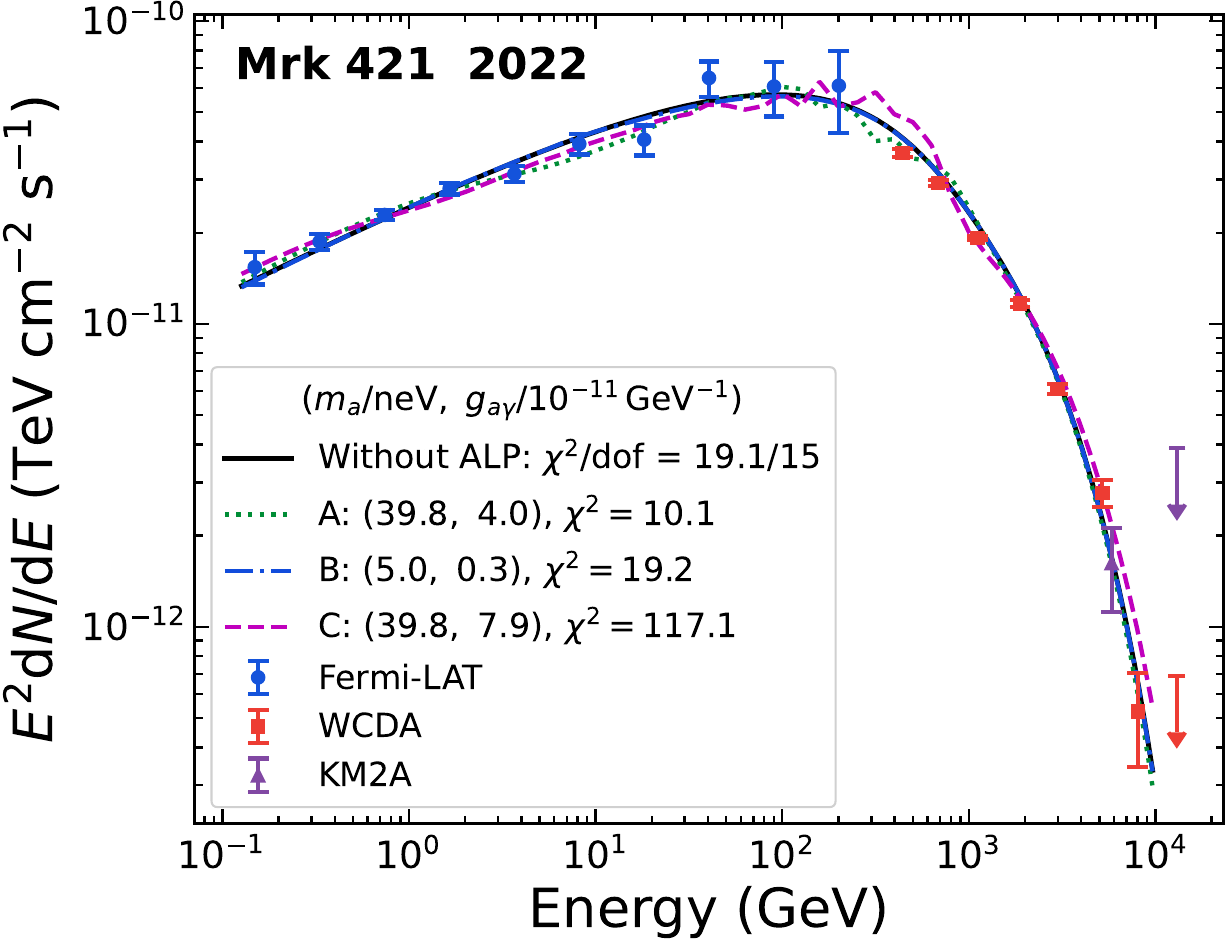}
\includegraphics[width=0.33\textwidth]{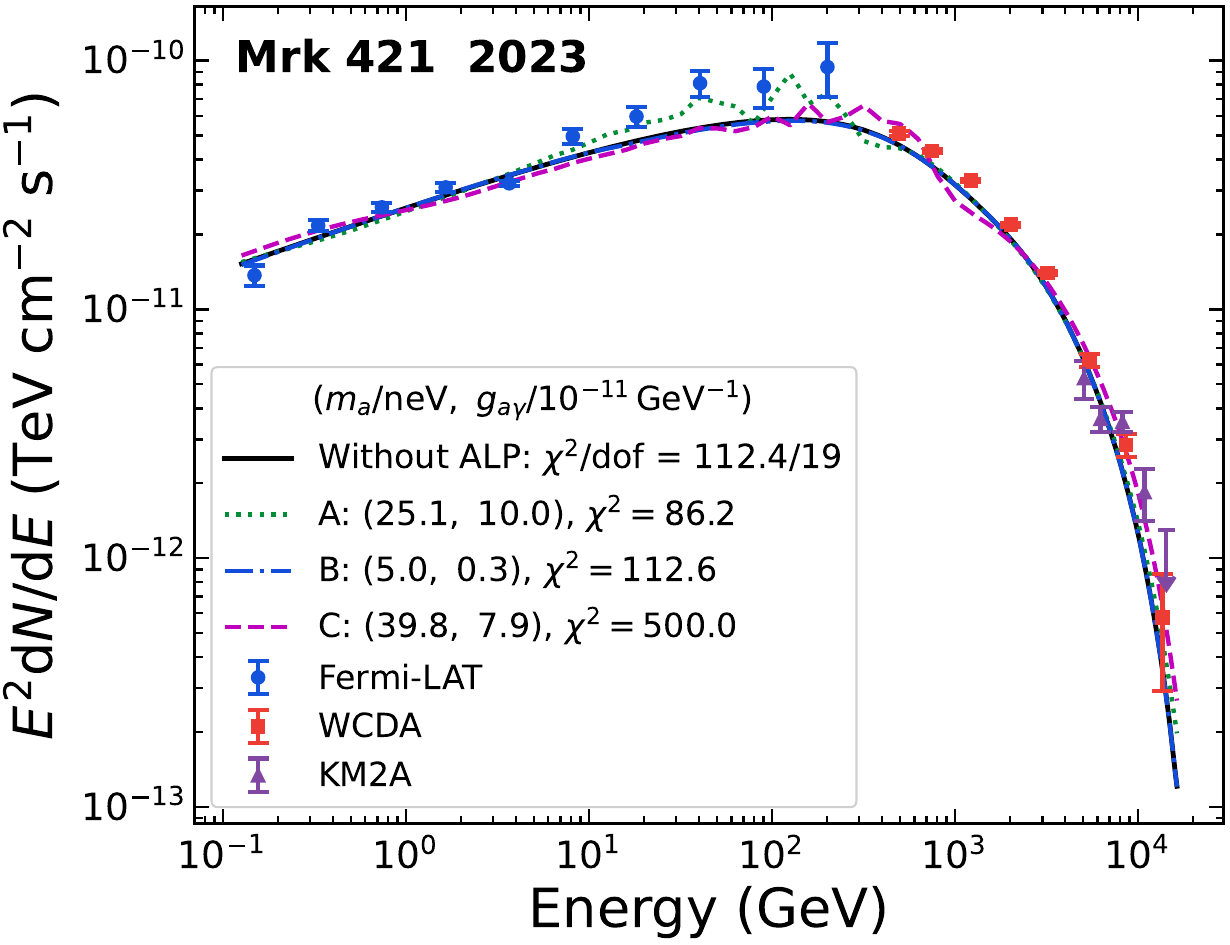}\includegraphics[width=0.33\textwidth]{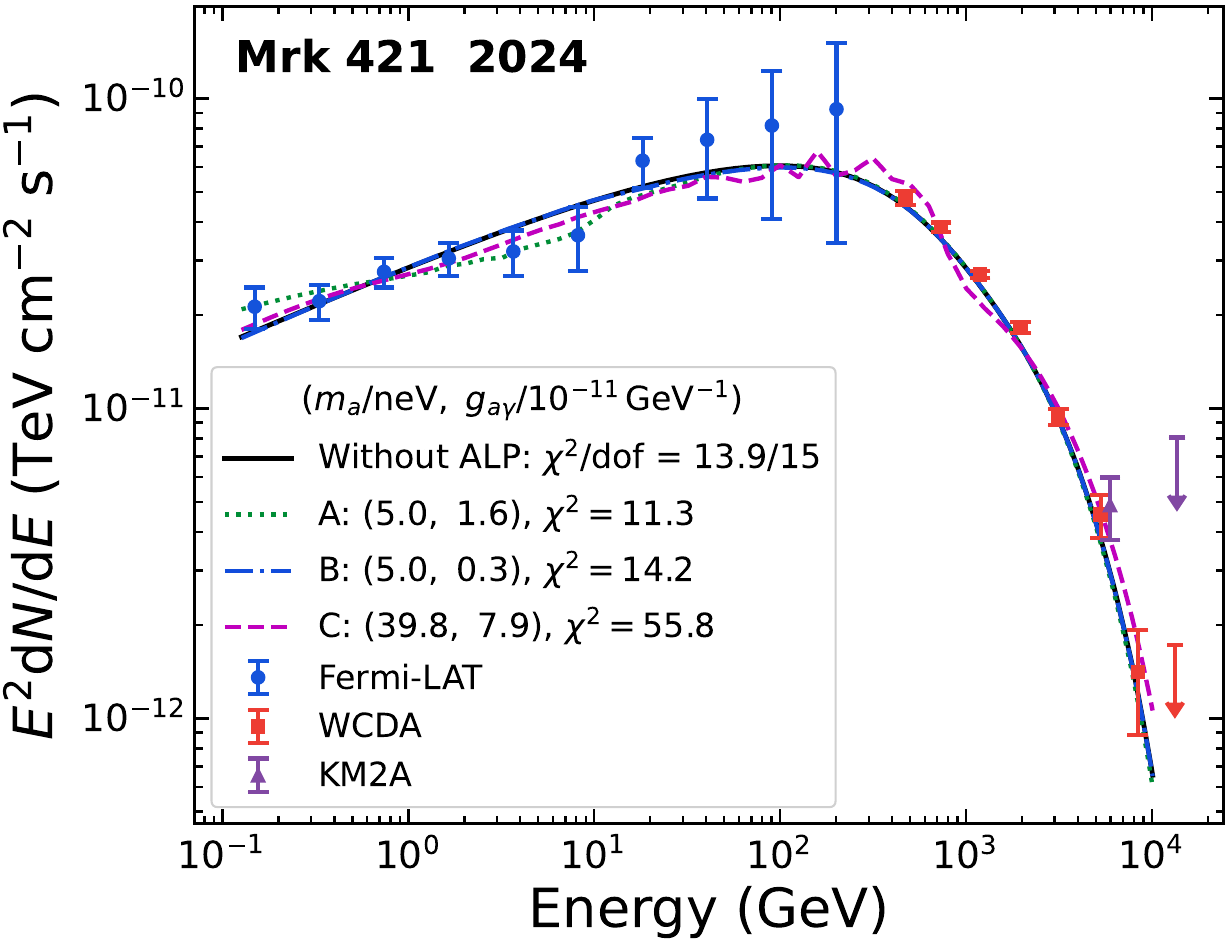}
\includegraphics[width=0.33\textwidth]{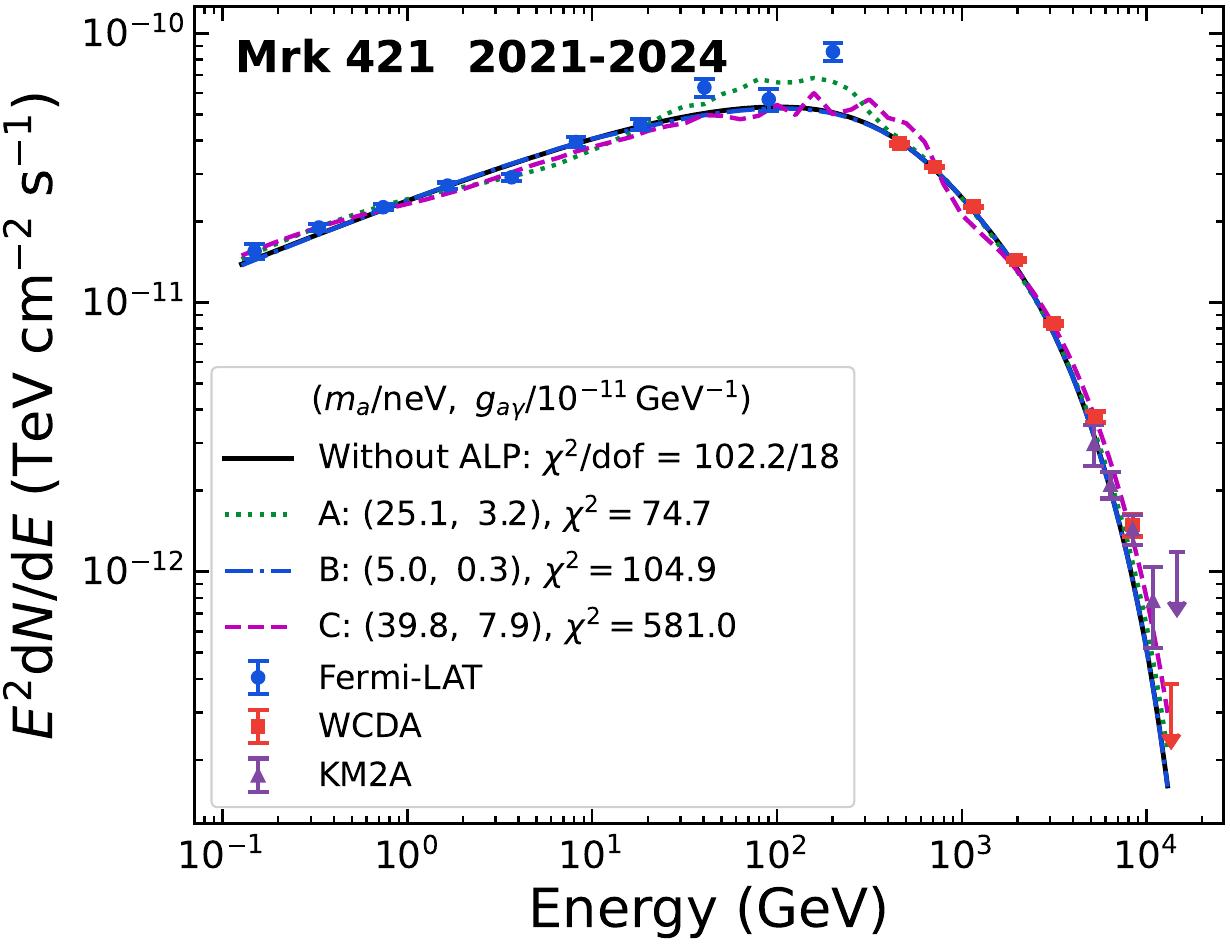}
\caption{SEDs of the five Mrk\,421 epochs analyzed in this work: the four calendar years 2021, 2022, 2023, and 2024, and the full three-year period 2021-2024.
The points show the Fermi-LAT, WCDA, and KM2A flux measurements.
The WCDA and KM2A flux upper limits are drawn as arrows for display only and are not included in the fits.
The black curve is the best fit under the null hypothesis (``Without ALP''), and the colored curves show ALP predictions for three parameter points $A$, $B$, and $C$.
Point $A$ is the global minimum of $\chi^2_{\rm ALP}$ over the scanned parameter plane for the corresponding epoch, while $B$ and $C$ illustrate additional parameter choices.
Their parameters $(m_a/\mathrm{neV},\,g_{a\gamma}/10^{-11}\,\mathrm{GeV}^{-1})$ and best-fit $\chi^2$ values are shown in each panel.}
\label{fig_dNdE_states}
\end{figure*}

We analyze the broadband gamma-ray observations of Mrk\,421 epoch by epoch.
The data are taken from the three-year LHAASO monitoring reported in Ref.~\cite{LHAASO:2026ujz}, which covers the period from March 2021 to March 2024 with an observational energy coverage from $0.4\,\rm TeV$ to $20\,\rm TeV$.
Following the quiescent 2021 period, the source entered an active phase in 2022, with 23 VHE outburst episodes identified over the observation period.
We consider five epochs: the four calendar years 2021, 2022, 2023, and 2024 (with 2021 and 2024 partial), and the full three-year period from March 2021 to March 2024.
For each epoch the broadband SED is built from the time-averaged Fermi-LAT and LHAASO flux points of that epoch, whose values and uncertainties are taken from that work.
The Fermi-LAT, Water Cherenkov Detector Array (WCDA), and Kilometer Square Array (KM2A) flux measurements of the five epochs are displayed in Fig.~\ref{fig_dNdE_states}.
The WCDA and KM2A upper limits are shown as arrows for display only and are not included in the spectral fits.

Earlier ALP studies of blazar spectra compared a larger set of four intrinsic forms (exponential-cutoff and super-exponential-cutoff power laws, and log-parabola forms with and without a cutoff), as summarized in Ref.~\cite{Li:2021zms}.
Although the intrinsic spectrum is not known a priori, that comparison found no significant dependence of the inferred ALP constraints on the selected spectral model.
Here, to treat all five epochs in a uniform way, we do not perform an independent model comparison for each epoch.
Instead, we follow the spectral description adopted for the joint GeV-TeV SED in Ref.~\cite{LHAASO:2026ujz} and use the power law with a sub-exponential cutoff (PSEC),
\begin{equation}
\Phi_{\rm int}(E)=N_0\left(\frac{E}{200\,\mathrm{GeV}}\right)^{-\alpha}\exp\!\left(-\sqrt{\frac{E}{E_c}}\right)\, .
\end{equation}
Here, $\Phi_{\rm int}(E)$ denotes the intrinsic differential energy flux, with energies in GeV; $N_0$ is its overall normalization at $200\,\mathrm{GeV}$, dimensionless $\alpha$ controls the low-energy power-law slope, and $E_c$ sets the characteristic energy scale of the high-energy cutoff.
The spectrum smoothly steepens as $E$ approaches and exceeds $E_c$.

In extragalactic propagation, VHE photons are subject to attenuation via pair production interactions with the EBL.
This absorption effect is incorporated by multiplying the intrinsic spectrum with a factor $e^{-\tau(E,z)}$, where $\tau$ is the optical depth computed with the EBL model of Ref.~\cite{Saldana-Lopez:2020qzx}, which is the model adopted in deriving the LHAASO SEDs of the epochs analyzed here.
The impact of EBL absorption on ALP-induced spectral irregularities has been examined in Refs.~\cite{Li:2022pqa, Li:2024jlc}.
For each epoch we fit the PSEC form to the same data with the same attenuation, where
\begin{equation}
\chi_{\rm null}^2=\sum_{i=1}^{N}\left[\frac{e^{-\tau(E_i,z)}\,\Phi_{\rm int}(E_i)-\psi(E_i)}{\delta(E_i)}\right]^2\, ,
\label{eq:chi2null}
\end{equation}
$N$ is the number of flux measurements used in the fit, so that ${\rm d.o.f.}=N-3$.
The PSEC form is kept fixed in the subsequent ALP scan while its three spectral parameters are re-minimized.
For each energy bin, the predicted flux is obtained by averaging the full model over the bin interval with a top-hat response rather than evaluating it only at the bin reference energy.
To simplify the notation, the $\chi^2$ expressions retain $E_i$ as a bin label, while the model prediction in each term denotes its bin-averaged value.
The best-fit SEDs under the null hypothesis are shown as the black curves in Fig.~\ref{fig_dNdE_states}, with the corresponding $\chi^2_{\rm null}/{\rm d.o.f.}$ values given in each panel.

\section{ALP-photon conversion framework}
\label{sec_ALP}

Next, we investigate the impact of ALP-photon oscillations on the propagation of VHE gamma-rays from Mrk\,421 to Earth.
In a transverse homogeneous magnetic field, the conversion probability in the weak-mixing regime can be analytically expressed as
\begin{equation}
    \mathcal{P}_{a\gamma}=\left(\frac{g_{a\gamma}B_T L_{\rm osc}}{2\pi}\right)^2 \sin^2\left(\frac{\pi s}{L_{\rm osc}}\right)\, ,
\end{equation}
where $B_T$ is the transverse magnetic field component, $L_{\rm osc}$ is the oscillation length, and $s$ is the propagation distance along the line of sight.
However, astrophysical magnetic fields are typically turbulent and inhomogeneous.
To model this, the magnetic field is commonly discretized into a domain-like structure, where each domain is treated as a uniform slab with a constant magnetic field strength and a randomly oriented direction.
In this framework, the evolution of the ALP-photon system is rigorously described using the density matrix formalism.
The final photon survival probability (i.e., the photon-to-photon conversion probability) is given by
\begin{equation}
\mathcal{P}_{\gamma\gamma}={\rm Tr}\left(\hat{\rho}_\gamma \mathcal{T}(s)\rho(0)\mathcal{T}^\dagger(s)\right)\, ,
\end{equation}
where the domains are numbered from the source toward Earth and $\mathcal{T}(s)=\mathcal{T}_{N_{\rm dom}}\cdots\mathcal{T}_1$.
The initial state for an unpolarized photon beam is represented by the normalized density matrix $\rho(0)=\frac{1}{2}{\rm diag}(1,1,0)$, and the orthogonal projection operator onto the photon subspace is $\hat{\rho}_\gamma = {\rm diag}(1,1,0)$ in the $(A_\parallel, A_\perp, a)$ basis.
For detailed discussions of ALP-photon conversion in astrophysical magnetic fields, see Refs.~\cite{DeAngelis:2011id, Li:2022mcf, Gines:2024ekm}.

The propagation of VHE gamma-rays from the central engine of Mrk\,421 to Earth spans a vast cosmological distance, traversing environments with distinct physical conditions.
Since the ALP-photon oscillation probability is highly sensitive to the local magnetic field topology and ambient plasma density, the line of sight must be rigorously partitioned into three regions, each requiring a specific modeling approach: (i) the blazar jet, characterized by intense, structured magnetic fields and dense relativistic plasmas near the supermassive black hole; (ii) the intergalactic medium (IGM), which dominates the propagation path but contains tenuous plasma and negligible large-scale magnetic fields; and (iii) the Milky Way, where photons encounter the complex magnetized interstellar medium before reaching the detector.
By modeling ALP-photon mixing independently within each zone and multiplying the corresponding transfer matrices, we obtain the net photon survival probability at Earth.

We first consider the source region, specifically the blazar jet, which is characterized by a transverse magnetic field profile $B(r)=B_0\left(r/r_{\rm VHE}\right)^{-1}$, coupled with an electron density distribution $n_{\rm el}(r)=n_0\left(r/r_{\rm VHE}\right)^{-2}$.
Here, $R_{\rm VHE}$ is the radius of the emission region and $\delta_{\rm D}=E_L/E_j$ is the Doppler factor, with $E_j$ and $E_L$ denoting photon energies in the jet co-moving and observer's frames, respectively.
We take $r_{\rm VHE}=R_{\rm VHE}\delta_{\rm D}$ as the distance from the central supermassive black hole to the VHE emission zone.
The parameters $B_0$ and $n_0$ represent the magnetic field strength and electron density at $r_{\rm VHE}$, respectively.
For all five epochs, we adopt $B_0$, $R_{\rm VHE}$, and $\delta_{\rm D}$ from the steady-state one-zone synchrotron self-Compton (SSC) fit reported in Ref.~\cite{LHAASO:2026ujz}, and fix $n_0=3\times10^3\,\mathrm{cm}^{-3}$.
The photon survival probability $\mathcal{P}_{\gamma\gamma}(E;m_a,g_{a\gamma})$ is evaluated using this jet configuration.
Beyond the kpc-scale jet ($r \gtrsim 1\, \mathrm{kpc}$), the magnetic field drops rapidly and the host galaxy's interstellar medium is assumed to be too tenuous and weakly magnetized to induce significant conversion; thus, these outer regions are neglected.

Second, as the beam traverses the intergalactic space, we primarily account for the EBL absorption via electron-positron pair production.
Although intergalactic magnetic fields (IGMF) exist, their strengths are severely constrained to upper limits of $\mathcal{O}(1)\, \mathrm{nG}$~\cite{Ade:2015cva, Pshirkov:2015tua}.
Consequently, ALP-photon mixing in the IGM is highly suppressed and safely negligible for the parameter space considered in this work.
Within this region the attenuation is applied to the photon amplitude carried by the transfer matrix
\begin{align}
\mathcal{T}_{\rm IGM}={\rm diag}\left(e^{-\tau(E,z)/2},\;e^{-\tau(E,z)/2},\;1\right)\, ,
\end{align}
so that the survival probability accumulated along the full line of sight already contains the factor $e^{-\tau(E,z)}$.
In the limit $g_{a\gamma}\to0$, the transfer matrices for the jet and the Galactic magnetic field each reduce to the identity matrix, and $\mathcal{P}_{\gamma\gamma}\to e^{-\tau(E,z)}$, which is precisely the null-hypothesis prediction of Sec.~\ref{sec_null}.

Third, upon entering the Milky Way, the gamma-rays encounter a structured and relatively strong Galactic magnetic field (GMF), which can resume the energy-dependent ALP-photon conversion process.
To accurately capture the cumulative propagation effects in this final stage, we model the GMF employing the standard Jansson-Farrar parameterization, which incorporates the regular disk, the toroidal halo, and the poloidal ``X-field'' component near the Galactic center~\cite{Jansson:2012pc, Jansson:2012rt, Planck:2016gdp}.

In our analysis, the photon survival probability is evaluated numerically using the publicly available {\tt gammaALPs} package~\cite{Meyer:2021pbp}.
This Python framework solves the coupled ALP-photon propagation equations in user-specified astrophysical magnetic fields and includes models for the blazar jet and the GMF used in this work.
The resulting energy-dependent survival probability is then used directly in the broadband SED fits described below.

\section{Constraints on ALP-photon coupling}
\label{sec_results}

\begin{figure*}[t]
\centering
\includegraphics[width=0.33\textwidth]{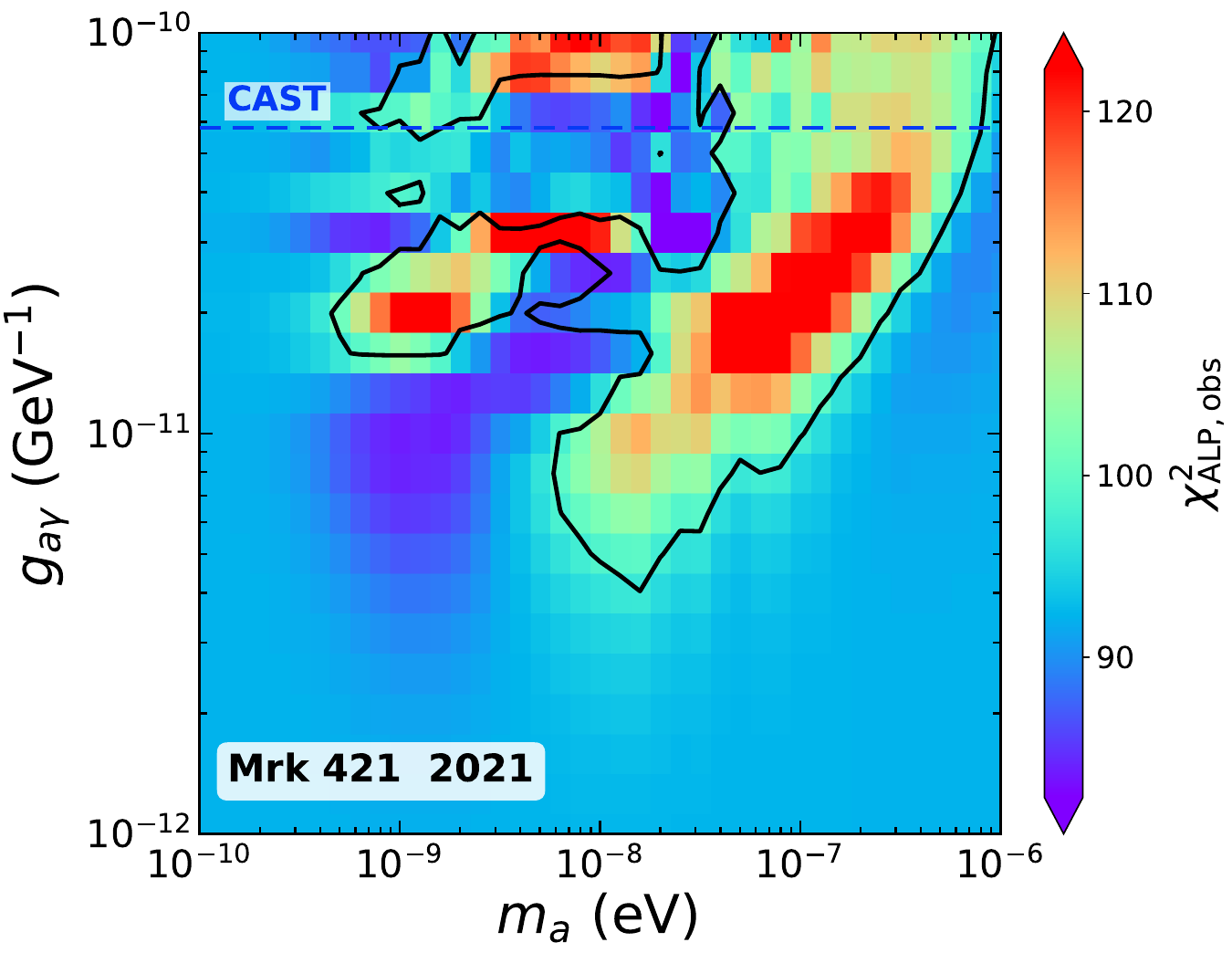}\includegraphics[width=0.33\textwidth]{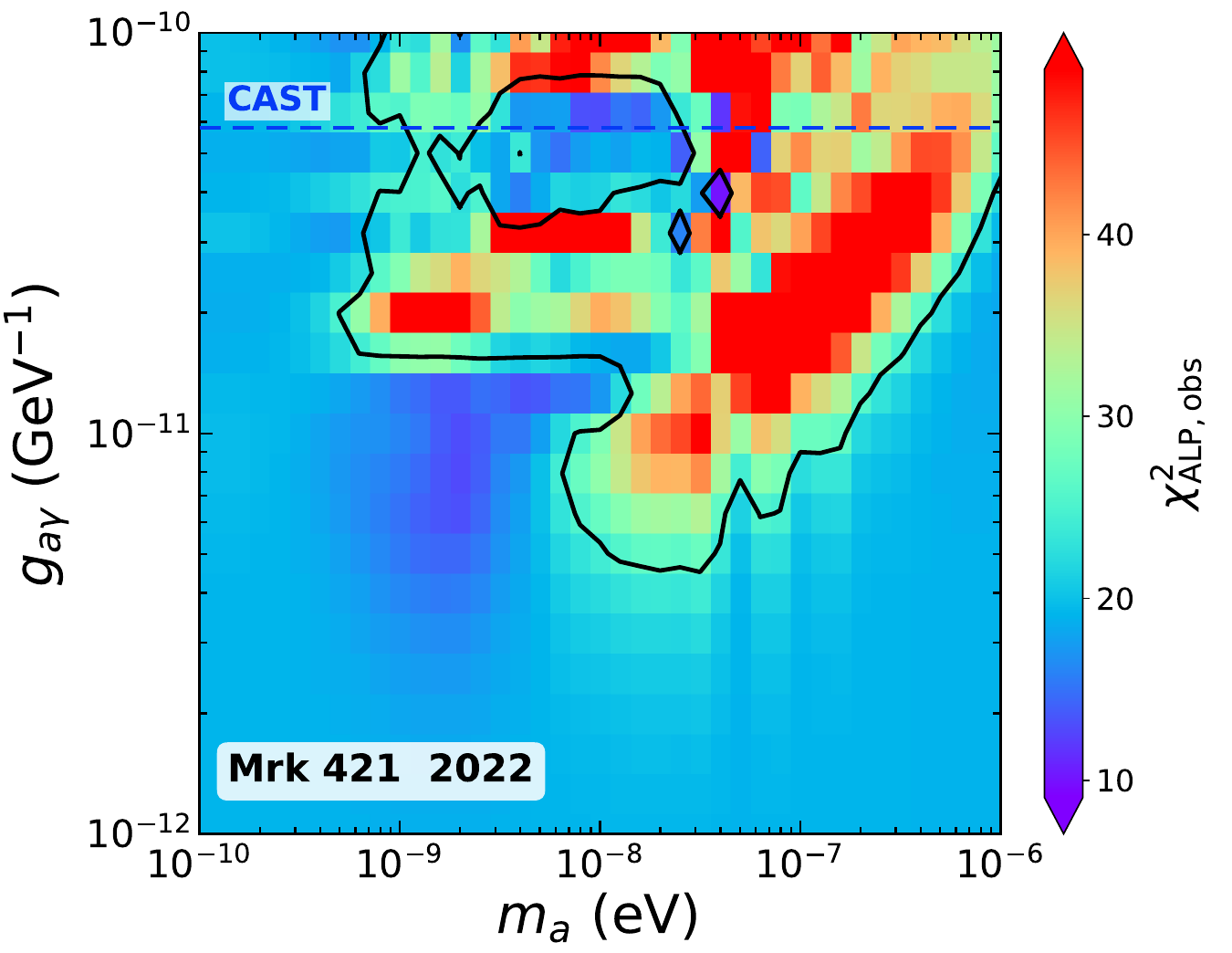}
\includegraphics[width=0.33\textwidth]{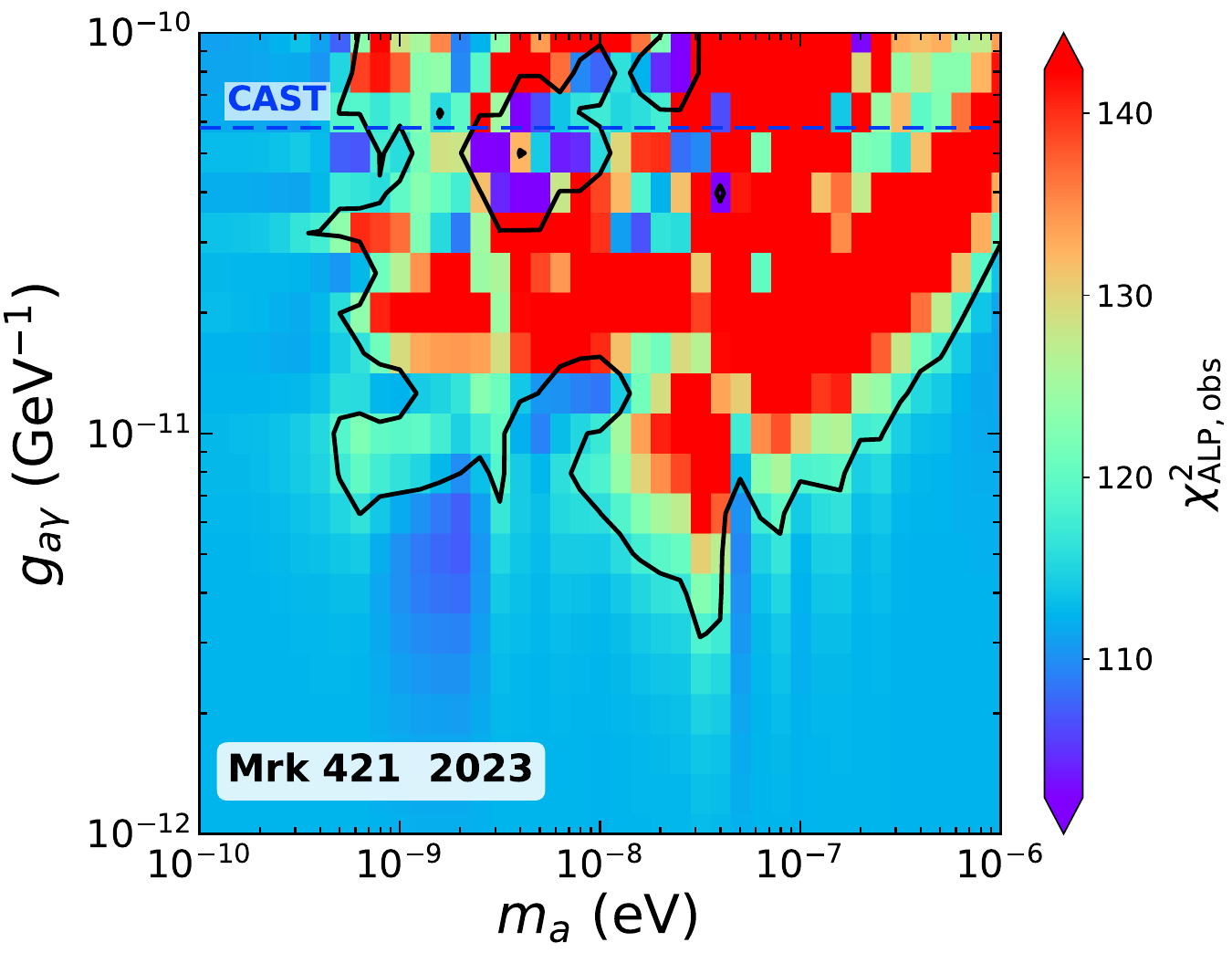}\includegraphics[width=0.33\textwidth]{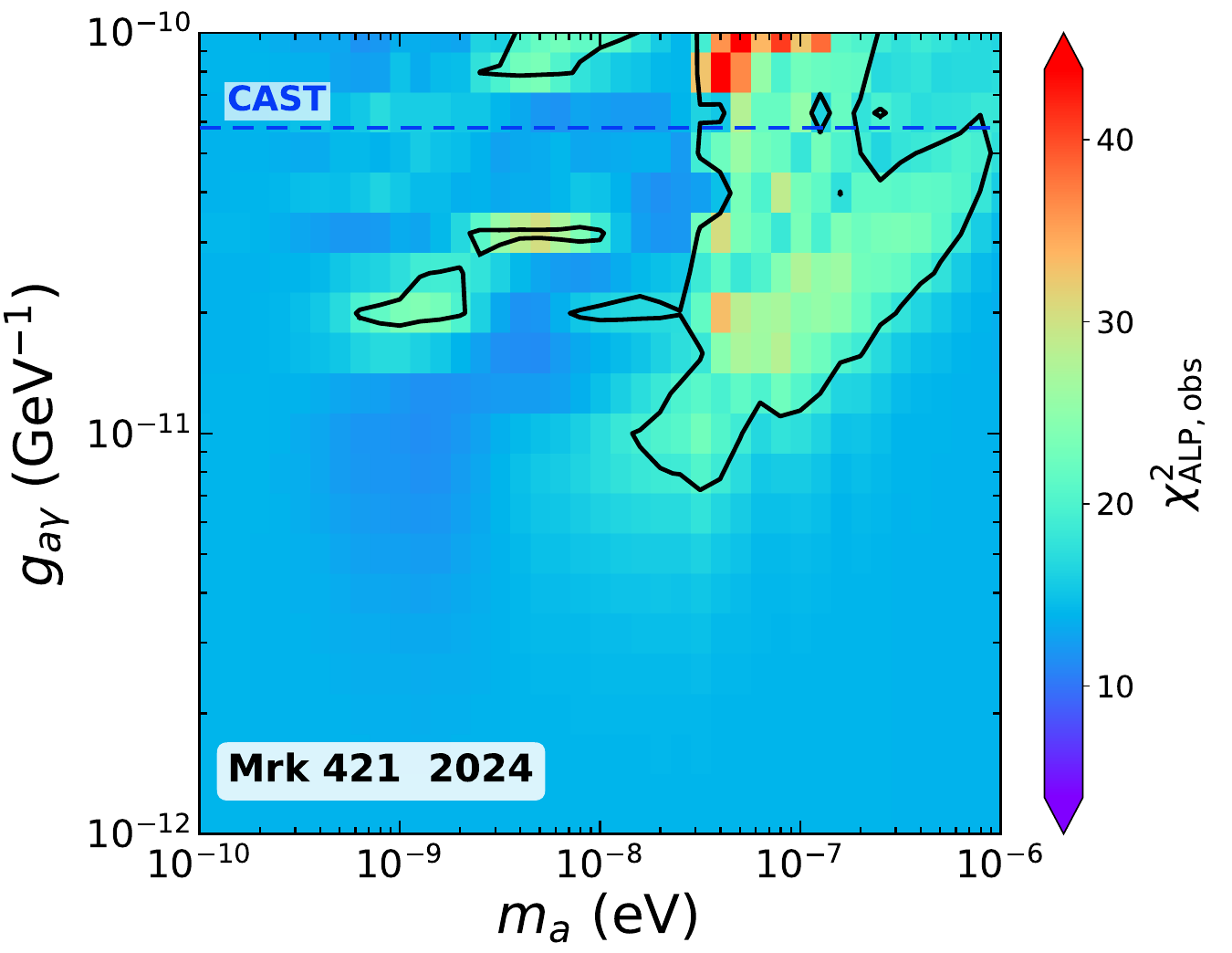}
\includegraphics[width=0.33\textwidth]{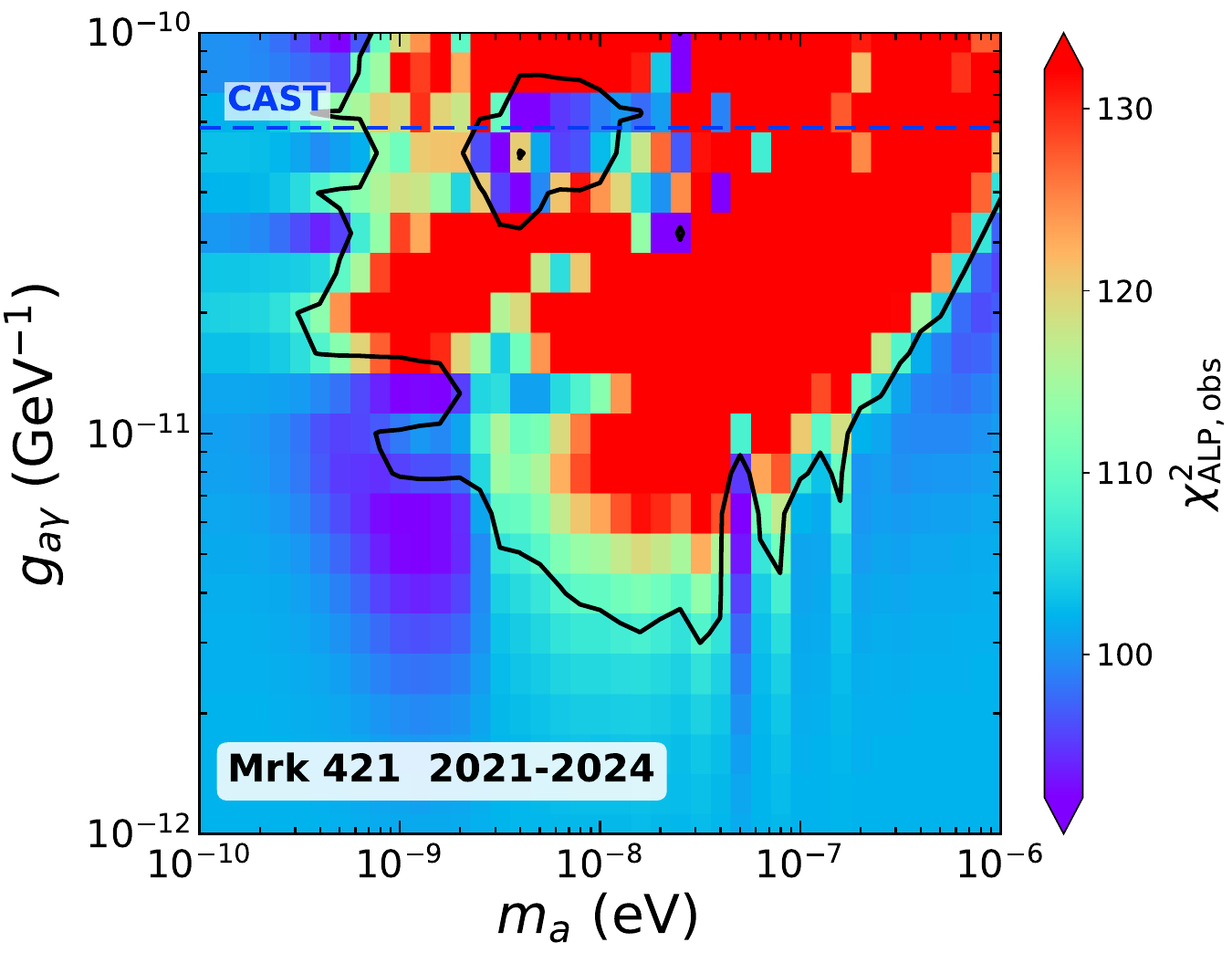}
\caption{The best-fit chi-square $\chi_{\rm ALP}^2$ of the observed data in the $\{m_a, \, g_{a\gamma}\}$ plane for each of the five epochs: 2021, 2022, 2023, 2024, and 2021-2024.
The CAST bound~\cite{CAST:2024eil} is shown for reference.
The black contours mark the 95\% ${\rm CL}_s$ exclusion boundaries (${\rm CL}_s=0.05$) derived from the same parameter scans.}
\label{fig_contour_states}
\end{figure*}

Based on the photon survival probability $\mathcal{P}_{\gamma\gamma}$ derived in the preceding section, we evaluate the goodness-of-fit under the ALP hypothesis for each epoch by defining the chi-square statistic
\begin{align}
\chi_{\rm ALP}^2=\sum_{i=1}^{N}\left[\frac{\mathcal{P}_{\gamma\gamma}(E_i;m_a,g_{a\gamma})\,\Phi_{\rm int}(E_i)-\psi(E_i)}{\delta(E_i)}\right]^2\, ,
\label{chi2alp}
\end{align}
where the ALP parameters $(m_a,g_{a\gamma})$ are common to all energy bins of the epoch, whereas the three spectral parameters of $\Phi_{\rm int}$ are re-minimized at each point of the plane.
$\mathcal{P}_{\gamma\gamma}$ includes the EBL attenuation and reduces to $e^{-\tau(E,z)}$ for vanishing coupling, so that Eq.~\eqref{chi2alp} coincides with the null-hypothesis chi-square in that limit and the quantity defined below is measured against a consistent baseline.
For orientation we show in Fig.~\ref{fig_contour_states} the same scan for each epoch.
The ALP predictions for three representative points of each epoch are shown as the colored curves in Fig.~\ref{fig_dNdE_states}.
Relative to the null hypothesis, the inclusion of ALP-photon mixing lowers the chi-square in some of the epochs, although the improvement is not statistically significant.

For a given ALP parameter point $(m_a,g_{a\gamma})$, we define the test statistic (TS) as the likelihood ratio~\cite{Gao:2023dvn}
\begin{equation}
\begin{split}
{\rm TS}(m_a,g_{a\gamma})&=-2\ln\left[\frac{\mathcal{L}_1(\widehat{\bm{\theta}};m_a,g_{a\gamma})}{\mathcal{L}_0(\hat{\bm{\theta}})}\right]\\
&=\chi_{\rm ALP}^2-\chi_{\rm null}^2\, ,
\end{split}
\label{eq:TS}
\end{equation}
where $\mathcal{L}_0$ and $\mathcal{L}_1$ are the likelihoods under the null and ALP hypotheses, $\hat{\bm{\theta}}$ and $\widehat{\bm{\theta}}$ are the spectral parameters maximizing them, and the likelihood is related to the chi-square by $\mathcal{L}=\exp(-\chi^2/2)$.
Because the null hypothesis lies on the boundary of the parameter space and the ALP mass is unidentifiable when $g_{a\gamma}=0$, the standard regularity conditions for Wilks' theorem are not satisfied.
The TS therefore does not follow a $\chi^2$ distribution, and Monte Carlo simulations are needed to establish the exclusion.
To test whether the point is excluded, we follow the modified frequentist ${\rm CL}_s$ method~\cite{Junk:1999kv, Read:2002hq} and generate two sets of mock spectra, one under the ALP hypothesis and one under the null hypothesis, with the flux in each energy bin drawn from a Gaussian distribution whose mean is the predicted flux and whose standard deviation is the measured uncertainty.
The size of our simulation sample for each parameter point and each hypothesis is $5\times10^{3}$.
For each mock spectrum, the nuisance parameters are re-minimized before evaluating the TS.
These two sets give the TS distributions $\{{\rm TS}\}_{s+b}$ and $\{{\rm TS}\}_b$, respectively.
With ${\rm TS}_{\rm obs}$ computed from the real data, the ${\rm CL}_s$ value is defined as
\begin{equation}
{\rm CL}_s=\frac{{\rm CL}_{s+b}}{{\rm CL}_b}\, ,
\label{eq:CLs}
\end{equation}
where ${\rm CL}_{s+b}$ and ${\rm CL}_b$ are the probabilities of obtaining a TS value larger than ${\rm TS}_{\rm obs}$ from the $\{{\rm TS}\}_{s+b}$ and $\{{\rm TS}\}_b$ distributions, respectively.
A parameter point is excluded when ${\rm CL}_s<0.05$.
Because finite Monte Carlo samples can make direct tail counting unstable near this exclusion boundary, we fit both TS histograms with Gaussian functions and integrate the fitted distributions to determine ${\rm CL}_{s+b}$ and ${\rm CL}_b$ in this region.
Applying this procedure over the $\{m_a, \, g_{a\gamma}\}$ plane yields the exclusion regions shown as the black contours in Fig.~\ref{fig_contour_states}.

\begin{figure*}[t]
\centering
\includegraphics[width=0.825\textwidth]{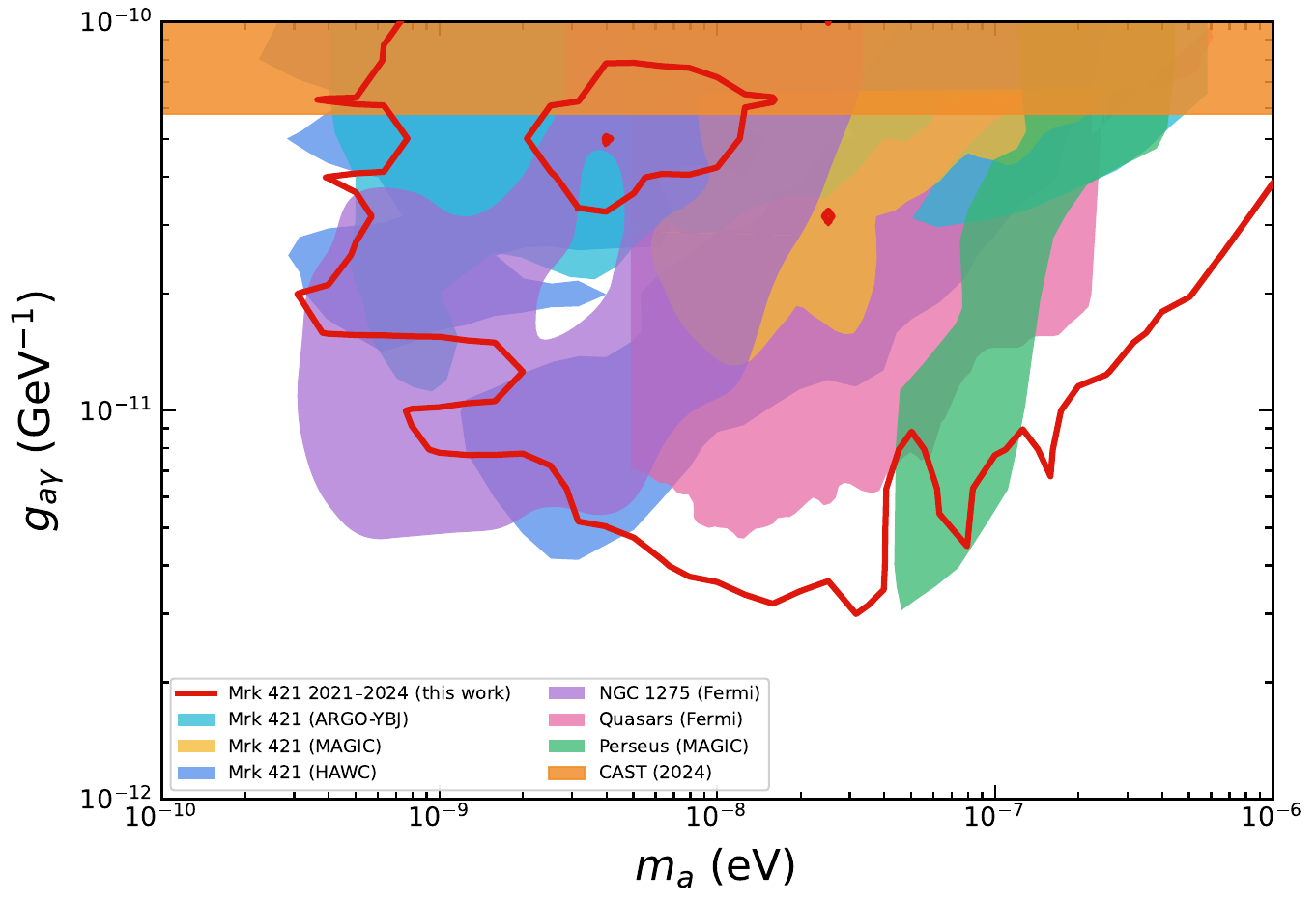}
\caption{The ALP-photon bounds in the $\{m_a, \, g_{a\gamma}\}$ plane.
The thick red contours mark the 95\% ${\rm CL}_s$ exclusion boundaries (${\rm CL}_s=0.05$) from the three-year epoch 2021-2024 of this work, obtained from the LHAASO and simultaneous Fermi-LAT spectra.
Other bounds are adapted from the {\tt AxionLimits} compilation~\cite{ciaran_o_hare_2020_3932430}, with Mrk\,421 (ARGO-YBJ)~\cite{Li:2020pcn}, Mrk\,421 (MAGIC)~\cite{Li:2021gxs}, Mrk\,421 (HAWC)~\cite{Li:2024zst}, NGC\,1275 (Fermi)~\cite{TheFermi-LAT:2016zue}, Quasars (Fermi)~\cite{Davies:2022wvj}, Perseus (MAGIC)~\cite{MAGIC:2024arq}, and CAST (2024)~\cite{CAST:2024eil}.
In the mass interval $5.0\times10^{-9}\,\mathrm{eV}\lesssim m_a\lesssim4.0\times10^{-8}\,\mathrm{eV}$, the present constraint is stronger than the earlier Mrk\,421 limits shown in the figure, which were derived with different VHE instruments and exposure windows, and it is comparable to the strongest astrophysical constraints to date.}
\label{fig_compare_mrk421}
\end{figure*}

Using the ${\rm CL}_s<0.05$ exclusion criterion, we derive from the three-year epoch 2021-2024, which carries the full LHAASO exposure, the 95\% ${\rm CL}_s$ upper limit on the ALP-photon coupling in the mass range $5.0\times10^{-9}\,\mathrm{eV}\lesssim m_a\lesssim4.0\times10^{-8}\,\mathrm{eV}$:
\begin{equation}
g_{a\gamma} \lesssim 3.0\times 10^{-12}\,\mathrm{GeV}^{-1} \quad (95\%\ \mathrm{CL}_s\ \text{exclusion})\, .
\end{equation}
This bound is set by the absence of a significant ALP-induced distortion in the broadband SED.
The LHAASO observations cover $0.4$-$20\,\rm TeV$, with the highest significant spectral point reaching about $13\,\rm TeV$; higher-energy flux points are predominantly upper limits and are not included in the fit.
The low redshift of Mrk\,421 ($z=0.031$) keeps the EBL optical depth small and its modeling uncertainty under control.
The yearly epochs give weaker limits, as expected from their reduced exposure.
As illustrated in Fig.~\ref{fig_compare_mrk421}, for this mass range the three-year limit is stronger than the earlier Mrk\,421 bounds obtained with different VHE instruments, energy ranges, and exposure windows~\cite{Li:2020pcn, Li:2021gxs, Li:2024zst, Gao:2023dvn}, and it is comparable to the strongest constraints set by astrophysical probes to date.
Compared with the HAWC-based analysis~\cite{Li:2024zst}, which quotes $1.0\times10^{-9}\,\mathrm{eV}\lesssim m_a\lesssim1.0\times10^{-8}\,\mathrm{eV}$, the present LHAASO data extend to higher energies and contain more spectral points; since the ALP-photon oscillation length grows with energy at fixed $m_a$, the mass region where the constraint is strongest shifts to higher masses, beyond the upper end of the HAWC window.
The present bound is obtained within a Monte Carlo-calibrated ${\rm CL}_s$ framework using the three-year higher-energy LHAASO observations; these differences should be kept in mind when comparing the limits.

A comparison across the five epochs shows that the three-year limit is the strongest overall.
This is a direct consequence of the cumulative exposure: the three-year epoch is the time average over the full 2021-2024 campaign, so its flux points combine the complete Fermi-LAT and LHAASO statistics, carry the smallest uncertainties, and have the most complete energy coverage.
Each calendar-year epoch uses only part of this exposure.
The truncated 2024 epoch covers only January through early March and therefore provides the weakest limit.
Although the quiescent 2021 period has the lowest flux (about 0.27 Crab Units (CU) in $0.4$-$20\,\rm TeV$~\cite{LHAASO:2026ujz}) and correspondingly larger relative uncertainties, its substantially longer coverage during 2021 yields a stronger limit than the 2024 epoch.
The two active years 2022 and 2023, with annual fluxes up to about 0.78 CU, provide the strongest yearly constraints, with 2023 giving the strongest yearly limit among the annual epochs; all four yearly limits remain weaker than the three-year result.
We emphasize that the three-year epoch is not a statistical combination of the four yearly epochs: it is the time-averaged spectrum over the full period, and the yearly spectra are subsets of the same data.
The stronger three-year bound therefore reflects the larger cumulative exposure rather than the addition of independent datasets, and the consistency of all five epochs, none of which shows a significant ALP preference, indicates that the result is not driven by a single year.

As an additional consistency check, we applied the same analysis to all 23 VHE outbursts of Mrk\,421.
The LHAASO campaign identified these events with durations of 1-19 days~\cite{LHAASO:2026ujz}; each individual outburst contains fewer spectral points than any of the five time-averaged epochs and is a subset of the three-year data rather than an independent dataset.
The resulting limits are all weaker than both the four yearly limits and the three-year limit, consistent with the expectation that the sensitivity scales with the exposure.
We therefore do not use the individual-outburst results to set the main constraint, but note that all are consistent with the null result obtained from the time-averaged epochs.

\section{Conclusions and discussion}
\label{sec_conclusion}

In summary, we have studied the nearby HBL object Mrk\,421 as a probe of the ALP-photon coupling, using a broadband gamma-ray dataset that combines three years of Fermi-LAT and LHAASO observations from March 2021 to March 2024.
Two features of this dataset shape the analysis.
The three-year monitoring spans states ranging from quiescence in 2021 to activity during 2022-2024.
We analyze the time-averaged broadband SEDs of the four calendar years 2021, 2022, 2023, and 2024, together with the full three-year period 2021-2024, i.e., five epochs in total.
Each epoch is fitted independently with the steady-state jet parameters adopted from Ref.~\cite{LHAASO:2026ujz}.
The same ALP parameter scan was applied independently to epochs with different flux and spectral shapes; none shows a significant preference for nonzero coupling.
The LHAASO observations cover $0.4$-$20\,\rm TeV$, with the highest significant detection at about $13\,\rm TeV$; higher-energy upper limits are not included in the fit.
The low redshift of the source keeps the EBL attenuation small and the associated modeling uncertainty limited.

Under the null hypothesis the SED of each epoch is described by the PSEC form of Sec.~\ref{sec_null}, attenuated by the EBL model of Ref.~\cite{Saldana-Lopez:2020qzx}.
The ALP analysis was built on the density-matrix treatment of ALP-photon mixing, with the line of sight partitioned into three regions: the jet, with a transverse field $B(r)=B_0(r/r_{\rm VHE})^{-1}$ and plasma density $n_{\rm el}(r)=n_0(r/r_{\rm VHE})^{-2}$; the IGM, of which only the EBL pair-production absorption was retained, since the IGMF is bounded at the sub-nG to nG level and the corresponding conversion is negligible; and the Galaxy, where the regular field follows the Jansson-Farrar parameterization.
The transfer matrices of the three regions were multiplied to give the photon survival probability at Earth.

Minimizing $\chi^2_{\rm ALP}$ over the three spectral parameters of each epoch at each point of the $\{m_a, \, g_{a\gamma}\}$ plane, with the PSEC form kept as in Sec.~\ref{sec_null}, and using the 95\% ${\rm CL}_s$ exclusion criterion (${\rm CL}_s<0.05$), we obtain the exclusion regions shown in Fig.~\ref{fig_contour_states}.
For the three-year epoch 2021-2024, in the mass window $5.0\times10^{-9}\,\mathrm{eV}\lesssim m_a\lesssim4.0\times10^{-8}\,\mathrm{eV}$, we obtain the upper limit $g_{a\gamma}\lesssim 3.0\times10^{-12}\,{\rm GeV}^{-1}$; the yearly epochs give weaker limits.
Adding ALP-photon conversion lowers the chi-square in some epochs, but the improvement is not statistically significant, and we do not read it as evidence for ALP-photon conversion.
Leaving these parameters free for each epoch allows part of any broadband softening to be absorbed by the source model, so the quoted number is an upper limit within the adopted parameterization of source and propagation.

Within this window the limit is stronger than these earlier Mrk\,421 limits, and it is comparable to the strongest constraints set by astrophysical probes in this mass range.
It is obtained here with a different VHE instrument and exposure window, which supports Mrk\,421 as a reliable probe of the ALP-photon coupling.
Extending the LHAASO baseline would add exposure in the $0.4$-$20\,\rm TeV$ range, the high-energy lever arm that Sec.~\ref{sec_results} exploits, and would sharpen the bound further.

\noindent{\bf Note Added.}---%
While this work was being finalized, Ref.~\cite{Qin:2026hkx} analyzed the same five-epoch Fermi-LAT and LHAASO dataset of Mrk\,421 using a joint $\chi^2$ profile likelihood that includes a Gaussian copula ($\rho_c=0.03$) to model weak inter-epoch correlations and optimizes the spectral nuisance parameters under the null hypothesis before profiling $(m_a,g_{a\gamma})$.
That work explores two jet models, a two-zone hybrid model and a single-zone hadronic model, and identifies the jet magnetic field as the dominant systematic.
Importantly, no Monte Carlo simulation is performed in that work to calibrate the TS distribution, and its 95\% profile-likelihood intervals are therefore based directly on the asymptotic thresholds $\Delta\chi^2=5.99$ (two-dimensional) and $\Delta\chi^2=2.71$ (one-dimensional).
Such calibration is particularly informative for ALP searches because the best-fit point lies on the boundary $g_{a\gamma}=0$, the ALP mass is not identifiable under the null hypothesis, and the likelihood is non-quadratic and oscillatory in $m_a$.

By contrast, the present analysis applies the ${\rm CL}_s$ method epoch by epoch, with the TS distributions calibrated by Monte Carlo simulations and without combining the epochs, and adopts the jet parameters of Ref.~\cite{LHAASO:2026ujz}.
The combined fit of Ref.~\cite{Qin:2026hkx} reaches $g_{a\gamma}<6.35\times10^{-13}\,\rm GeV^{-1}$ below $m_a\simeq10^{-9}\,\rm eV$ ($1\,\rm neV$), more stringent than the present bound.
For $5.0\times10^{-9}\,\mathrm{eV}\lesssim m_a\lesssim4.0\times10^{-8}\,\mathrm{eV}$, its two-zone limit is comparable to, or somewhat stronger than, our three-year limit $g_{a\gamma}\lesssim3.0\times10^{-12}\,\rm GeV^{-1}$, while its single-zone limit is of similar strength.
Although that work quotes somewhat stronger limits from the joint analysis, the two treatments agree at the order-of-magnitude level.

\medskip\noindent{\bf Acknowledgments.}---%
During the preparation of this manuscript, the authors used ChatGPT to assist with language polishing, consistency checks, and the organization of technical discussions.
The authors reviewed all AI-assisted output and take full responsibility for the scientific content, calculations, results, and conclusions.
This work was supported by the National Natural Science Foundation of China (Grants No.~12441504 and No.~12605184) and the Natural Science Foundation of Hunan Province (Grant No.~2026JJ60109).

\bibliography{references}
\end{document}